\documentclass[conference]{IEEEtran}
\IEEEoverridecommandlockouts
\usepackage{cite}
\usepackage{amsmath,amssymb}
\usepackage{graphicx}
\usepackage{booktabs}
\usepackage{array}
\usepackage[table]{xcolor}
\usepackage{tikz}
\usetikzlibrary{fit,positioning,calc}
\usepackage{url}
\usepackage{xurl}
\usepackage[hidelinks]{hyperref}

\makeatletter
\newcommand{\defval}[2]{\expandafter\def\csname pfval@#1\endcsname{#2}}
\newcommand{\val}[1]{\@ifundefined{pfval@#1}{\textcolor{red}{[#1]}}{\csname pfval@#1\endcsname}}
\makeatother

\newcommand{\toolname}{A-LEMS}
\newcommand{\toolcmd}{\texttt{alems}}

\defval{boardConstW}{24}
\defval{boardFitHiW}{1.3}
\defval{boardFitLoW}{$-$1.2}
\defval{boardMinusChipHi}{39}
\defval{boardMinusChipLo}{35}
\defval{boardSlope}{1.15}
\defval{boardW}{123}
\defval{bxAgBestJ}{3,381}
\defval{bxAgLeadBoard}{5.3}
\defval{bxAgLeadChip}{4.0}
\defval{bxAgLeadDcgm}{2.9}
\defval{bxAgLeadGpu}{1.7}
\defval{bxAgRunJ}{3,523}
\defval{bxEngAgBoard}{$-$11.9}
\defval{bxEngAgChip}{$-$13.3}
\defval{bxEngAgCpu}{$-$42.9}
\defval{bxEngAgCpuJ}{715}
\defval{bxEngAgDcgm}{$-$8.7}
\defval{bxEngAgGpu}{$-$7.8}
\defval{bxEngAgGpuJ}{501}
\defval{bxEngAgRestJ}{287}
\defval{bxEngLinBoard}{$+$1.9}
\defval{bxEngLinChip}{$+$0.06}
\defval{bxEngLinCpu}{$-$34.1}
\defval{bxEngLinCpuJ}{123}
\defval{bxEngLinDcgm}{$+$4.9}
\defval{bxEngLinGpu}{$+$5.7}
\defval{bxEngLinGpuJ}{82}
\defval{bxEngLinRestJ}{43}
\defval{bxJtokHi}{11.7}
\defval{bxJtokLo}{0.8}
\defval{bxJudged}{28}
\defval{bxLinBestJ}{760}
\defval{bxLinLeadBoard}{17.4}
\defval{bxLinLeadChip}{18.7}
\defval{bxLinLeadDcgm}{19.4}
\defval{bxLinLeadGpu}{20.4}
\defval{bxLinRunJ}{934}
\defval{bxPrecAgCpu}{38}
\defval{bxPrecAgGpu}{45}
\defval{bxPrecLinCpu}{19}
\defval{bxPrecLinGpu}{31}
\defval{bxShareHi}{61}
\defval{bxShareLo}{57}
\defval{bxTpsHi}{4.58}
\defval{bxTpsLo}{3.59}
\defval{bxWfBoardHi}{4.98}
\defval{bxWfBoardLo}{3.63}
\defval{bxWfChipHi}{5.05}
\defval{bxWfChipLo}{3.62}
\defval{bxWfGpuHi}{5.17}
\defval{bxWfGpuLo}{3.63}
\defval{campComp}{1,312}
\defval{campJud}{825}
\defval{campSub}{1,361}
\defval{campSucc}{538}
\defval{cfgJudgeTemp}{0}
\defval{cfgMaxTokens}{1,024}
\defval{cfgPlanTemp}{0}
\defval{cfgTemp}{0.7}
\defval{cgDiffPct}{$-$0.27}
\defval{cgW}{60}
\defval{chipW}{86}
\defval{chipWHi}{103}
\defval{chipWLo}{75}
\defval{chkCgFlag}{27}
\defval{chkCgHold}{1,548}
\defval{chkCgN}{1,575}
\defval{chkGapFlag}{93}
\defval{chkGapHold}{1,625}
\defval{chkGapN}{1,718}
\defval{chkGoalFlag}{0}
\defval{chkGoalHold}{1,655}
\defval{chkGoalN}{1,655}
\defval{chkPartsFlag}{0}
\defval{chkPartsHold}{1,718}
\defval{chkPartsN}{1,718}
\defval{chkRailPkgFlag}{18}
\defval{chkRailPkgHold}{1,557}
\defval{chkRailPkgN}{1,575}
\defval{chkWallFlag}{0}
\defval{chkWallHold}{1,718}
\defval{chkWallN}{1,718}
\defval{cpuECntW}{0.52}
\defval{cpuEW}{0.04}
\defval{cpuPCntW}{8.2}
\defval{cpuPRailW}{7.7}
\defval{cpuW}{9}
\defval{dcgmPctHi}{80.2}
\defval{dcgmPctLo}{78.5}
\defval{dcgmShortHi}{97}
\defval{dcgmShortLo}{56}
\defval{dcgmTIdleADc}{1.000}
\defval{dcgmTIdleAFw}{7.3}
\defval{dcgmTIdleAGap}{1.1}
\defval{dcgmTIdleANv}{0.852}
\defval{dcgmTIdleANvW}{6.2}
\defval{dcgmTIdleBDc}{0.995}
\defval{dcgmTIdleBFw}{16.6}
\defval{dcgmTIdleBGap}{3.0}
\defval{dcgmTIdleBNv}{0.817}
\defval{dcgmTIdleBNvW}{13.5}
\defval{dcgmTLoadDc}{1.000}
\defval{dcgmTLoadFw}{55.9}
\defval{dcgmTLoadGap}{13.7}
\defval{dcgmTLoadNv}{0.754}
\defval{dcgmTLoadNvW}{42.1}
\defval{dcgmTestLoadPct}{75}
\defval{dcgmTestNvmlDiffPct}{0.5}
\defval{dcgmW}{40}
\defval{decClear}{62}
\defval{decPrecGapPts}{4}
\defval{decTotal}{63}
\defval{decWfGapPts}{0.4}
\defval{dlaW}{0.13}
\defval{driftAgentEndW}{6.4}
\defval{driftAgentStartW}{1.0}
\defval{driftCpuEndW}{13.2}
\defval{driftCpuStartW}{7.5}
\defval{driftGpuHiW}{65}
\defval{driftGpuLoW}{47}
\defval{driftGpuW}{50}
\defval{dupExExpected}{267}
\defval{dupExId}{170}
\defval{dupExN}{1,862}
\defval{dupExPkgJ}{2,196}
\defval{dupExRailJ}{15,324}
\defval{dupExS}{26.66}
\defval{dupRatio}{7}
\defval{engAncAgEpgPct}{24}
\defval{engAncJudged}{3}
\defval{engAncLinEpgPct}{19}
\defval{engAnchorGpuPct}{26}
\defval{engAnchorGpuPctOld}{14}
\defval{engAnchorPkgPct}{26}
\defval{engAnchorPkgPctOld}{13}
\defval{engCampAgBoardChg}{$-$12}
\defval{engCampAgChg}{$-$13}
\defval{engCampAgPct}{13}
\defval{engCampAgSuccA}{64}
\defval{engCampAgSuccB}{64}
\defval{engCampAgSuccPts}{1}
\defval{engCampLinBoardChg}{2}
\defval{engCampLinChg}{0}
\defval{engCampLinPct}{0}
\defval{engCampLinSuccA}{58}
\defval{engCampLinSuccB}{57}
\defval{engCampLinSuccPts}{$-$1}
\defval{engEpcgKeys}{35}
\defval{engFirstGpuPct}{5.4}
\defval{engFirstPkgPct}{12.5}
\defval{exAOneCpuW}{8.1}
\defval{exAOneGpuW}{44.7}
\defval{exAOneJ}{2,253}
\defval{exAOneRestW}{25.0}
\defval{exAOneS}{29.0}
\defval{exAOneW}{77.8}
\defval{exAThreeCpuW}{8.2}
\defval{exAThreeGpuW}{45.6}
\defval{exAThreeJ}{2,382}
\defval{exAThreeRestW}{25.3}
\defval{exAThreeS}{30.1}
\defval{exAThreeW}{79.0}
\defval{exATwoCpuW}{8.3}
\defval{exATwoGpuW}{45.2}
\defval{exATwoJ}{2,041}
\defval{exATwoRestW}{25.1}
\defval{exATwoS}{26.0}
\defval{exATwoW}{78.6}
\defval{exAttempts}{3}
\defval{exCpuEJ}{37.4}
\defval{exCpuERailJ}{1.4}
\defval{exCpuWHi}{8.3}
\defval{exCpuWLo}{8.1}
\defval{exDcJ}{9,757}
\defval{exDcgmJ}{3,063}
\defval{exExtraPkgJ}{341}
\defval{exExtraRestJ}{109}
\defval{exExtraS}{4}
\defval{exFailedJ}{4,294}
\defval{exGoalId}{1645}
\defval{exGoalOverSuccessX}{2.8}
\defval{exGoalS}{85.1}
\defval{exGpuJ}{3,841}
\defval{exGpuWHi}{45.6}
\defval{exGpuWLo}{44.7}
\defval{exPkgJ}{6,676}
\defval{exPkgRailDiffPct}{0.04}
\defval{exRestWHi}{25.3}
\defval{exRestWLo}{25.0}
\defval{exSuccessJ}{2,382}
\defval{execHi}{75}
\defval{execLo}{66}
\defval{figThreeN}{1,718}
\defval{figTwoN}{1,575}
\defval{gapLimitS}{5}
\defval{gapMaxS}{52}
\defval{gpuRailDiffPct}{$-$0.44}
\defval{gpuRailW}{50}
\defval{gpuW}{50}
\defval{gpuWHi}{58}
\defval{gpuWLo}{44}
\defval{idleBoardW}{59.2}
\defval{idleCgW}{27.1}
\defval{idleChipW}{39.9}
\defval{idleCpuECntW}{0.37}
\defval{idleCpuERailW}{0.01}
\defval{idleCpuPCntW}{2.3}
\defval{idleCpuPRailW}{1.8}
\defval{idleCpuW}{2.7}
\defval{idleDcgmW}{21.0}
\defval{idleDlaW}{0.13}
\defval{idleGpuRailW}{24.6}
\defval{idleGpuW}{24.9}
\defval{idlePreregW}{8.6}
\defval{idleRestW}{12.5}
\defval{idleSocW}{39.6}
\defval{idleSysW}{59.7}
\defval{idleVcoreW}{4.7}
\defval{lbFpSavingPct}{43}
\defval{lbKeysAg}{46}
\defval{lbKeysLin}{46}
\defval{lbMatchedPairs}{57}
\defval{lbRailMaxPct}{0.20}
\defval{lbRailMaxPctOld}{0.08}
\defval{lbRailPct}{0.05}
\defval{lbRailPctOld}{0.03}
\defval{lbRailShortPts}{0.03}
\defval{lbRailShortPtsOld}{0.00}
\defval{lbSpreadX}{10}
\defval{maxAttempts}{6}
\defval{memOtherMaxGB}{3.3}
\defval{memPeakGB}{28}
\defval{memStartGB}{0.7}
\defval{modelLinHiJ}{7,459}
\defval{modelLinLoJ}{760}
\defval{modelLinX}{10}
\defval{nAiRuns}{1,718}
\defval{nCommonTasks}{46}
\defval{nCorrectGoals}{618}
\defval{nDupRuns}{10}
\defval{nExcludedGoals}{18}
\defval{nExcludedRuns}{18}
\defval{nGapRuns}{6}
\defval{nGoals}{1,655}
\defval{nGoalsCalib}{10}
\defval{nGoalsMain}{1,361}
\defval{nGoalsPause}{12}
\defval{nGoalsPilot}{178}
\defval{nGoalsRerun}{40}
\defval{nGoalsRetry}{54}
\defval{nJudgedGoals}{971}
\defval{nJudgedPct}{59}
\defval{nMemGrowthRuns}{289}
\defval{nModelCfgs}{7}
\defval{nModels}{6}
\defval{nNightOneMissingTasks}{7}
\defval{nRetryAttempts}{90}
\defval{nRetryGoals}{27}
\defval{nRetryTasks}{9}
\defval{nServerDownRuns}{2}
\defval{nSglangRuns}{342}
\defval{nSweepRuns}{1,361}
\defval{nTaskCategories}{15}
\defval{nTasks}{57}
\defval{nToolGoals}{83}
\defval{nToolInCommon}{6}
\defval{nToolJudged}{0}
\defval{nToolPathRuns}{95}
\defval{nToolTasks}{7}
\defval{nVllmRuns}{1,019}
\defval{nWfCfgs}{8}
\defval{phaseCoverPct}{99.8}
\defval{phasePowMaxPct}{11}
\defval{precAgBoardChg}{$-$47}
\defval{precAgBoardPct}{47}
\defval{precAgChipChg}{$-$46}
\defval{precAgChipPct}{46}
\defval{precAgSuccA}{82}
\defval{precAgSuccB}{86}
\defval{precAgSuccPts}{4}
\defval{precAgTimeA}{104.1}
\defval{precAgTimeB}{55.8}
\defval{precLinBoardChg}{$-$34}
\defval{precLinBoardPct}{34}
\defval{precLinChipChg}{$-$33}
\defval{precLinChipPct}{33}
\defval{precLinSuccA}{71}
\defval{precLinSuccB}{71}
\defval{precLinSuccPts}{0}
\defval{precLinTimeA}{19.3}
\defval{precLinTimeB}{9.9}
\defval{preregRestRsq}{0.95}
\defval{preregW}{12.9}
\defval{railMs}{100}
\defval{rdEngABoard}{+2}
\defval{rdEngAChip}{+0}
\defval{rdEngACpu}{$-$34}
\defval{rdEngADcgm}{+5}
\defval{rdEngAGpu}{+6}
\defval{rdEngAJudged}{28}
\defval{rdEngBBoard}{$-$-}
\defval{rdEngBChip}{$-$-}
\defval{rdEngBCpu}{$-$-}
\defval{rdEngBDcgm}{$-$-}
\defval{rdEngBGpu}{$-$-}
\defval{rdEngBJudged}{3}
\defval{rdEngCpuDown}{34}
\defval{rdEngGpuUp}{6}
\defval{rdPrecBoard}{$-$47}
\defval{rdPrecChip}{$-$46}
\defval{rdPrecCpu}{$-$38}
\defval{rdPrecDcgm}{$-$45}
\defval{rdPrecGpu}{$-$45}
\defval{rdPrecJudged}{28}
\defval{rdWfBoard}{+263}
\defval{rdWfChip}{+262}
\defval{rdWfCpu}{+246}
\defval{rdWfDcgm}{+263}
\defval{rdWfGpu}{+263}
\defval{rdWfJudged}{28}
\defval{restAboveIdleW}{13}
\defval{restW}{26}
\defval{restWHi}{27}
\defval{restWLo}{24}
\defval{sglangNegPct}{70}
\defval{shortGoalId}{999}
\defval{shortGoalS}{0.59}
\defval{shortPkgRailDiffPct}{3.6}
\defval{socW}{86}
\defval{specPsuW}{240}
\defval{specTdpW}{140}
\defval{sysAboveDcW}{0.5}
\defval{sysW}{124}
\defval{tokHi}{17.1}
\defval{tokLo}{1.4}
\defval{treeSumHiPct}{1.9}
\defval{treeSumLoPct}{1.5}
\defval{treeSumPct}{1.8}
\defval{trustFourEight}{0.42}
\defval{trustGeSixteen}{0.06}
\defval{trustLtHalf}{7.2}
\defval{trustOneTwo}{1.7}
\defval{vcoreCpuRsq}{0.14}
\defval{vcoreRestRsq}{0.98}
\defval{vcoreW}{14.3}
\defval{vllmNegPct}{0.0}
\defval{wfBXHi}{5.0}
\defval{wfBXLo}{3.6}
\defval{wfSuccDropPts}{0}
\defval{wfSuccHi}{14}
\defval{wfSuccLo}{0}
\defval{wfTokMaxPct}{8}
\defval{wfXHi}{5.1}
\defval{wfXHiNoTool}{5.1}
\defval{wfXLo}{3.6}
\defval{wfXLoNoTool}{3.6}
\defval{wrongAgN}{6}
\defval{wrongAgTot}{8}
\defval{wrongLinAll}{8 of 8}
\defval{wrongLinX}{2.9}
\defval{wrongMedHi}{11}
\defval{wrongMedLo}{3}
\defval{wrongTokX}{3.0}

\begin{document}
\bstctlcite{IEEEexample:BSTcontrol}

\title{Benchmarking the Energy of Successful AI Goals on the NVIDIA GB10: Readings, Trust and a Public Leaderboard}

\author{\IEEEauthorblockN{Deepak Panigrahy$^{*}$\IEEEauthorrefmark{1}, Sirisha Kota$^{*}$\IEEEauthorrefmark{2}, Alex Flesher\IEEEauthorrefmark{1}, Aakash Tyagi\IEEEauthorrefmark{1}, David Kebo Houngninou\IEEEauthorrefmark{1}, and Rabi Mahapatra\IEEEauthorrefmark{1}}
\IEEEauthorblockA{\IEEEauthorrefmark{1}Department of Computer Science and Engineering, Texas A\&M University, USA}
\IEEEauthorblockA{\IEEEauthorrefmark{2}Himalayan Research Foundation USA}
\IEEEauthorblockA{deepakp@tamu.edu, skota@thehimalayanfoundation.in, alexflesher03@tamu.edu, tyagi@tamu.edu, davidkebo@tamu.edu, rabi@tamu.edu}
\IEEEauthorblockA{$^{*}$Deepak Panigrahy and Sirisha Kota contributed equally to this work.}}

\maketitle
\thispagestyle{plain}
\pagestyle{plain}

\begin{abstract}
The energy efficiency of an AI system should be judged by how efficiently it accomplishes useful tasks, not only by how efficiently it generates tokens.
The distinction matters most for agents, where extra model calls, retries and wrong answers raise energy without a proportional gain in successful outcomes.
Measuring it requires choosing which hardware to count, and the NVIDIA GB10 exposes fifteen energy and power readings.
We developed the Agentic LLM Energy Measurement System (\toolname{}), which records all fifteen over every attempt at an AI goal, and used it to build GB10Bench: \val{nGoals} goals on one GB10 system, including a main campaign of \val{nGoalsMain} goals spanning \val{nTasks} tasks and \val{nModels} models, run as single calls and as agents on two serving engines.
Agents used \val{wfXLo} to \val{wfXHi} times as much chip energy per successful goal as single calls, at nearly the same energy per output token.
For one goal, reported energy ranged from \val{exDcgmJ}~J for the GPU, as measured by NVIDIA's DCGM, to \val{exDcJ}~J at the board input.
The GPU counter, DCGM, the package counter and the board ranked all eight configurations in the same order, yet the lead of the best agent over the runner-up grew from \val{bxAgLeadGpu}\% on the GPU counter to \val{bxAgLeadBoard}\% at the board.
Comparing readings that cover the same hardware cross-checked every attempt and exposed faulty records that a duration cutoff would have accepted.
These findings motivate an outcome-centric, measurement-aware approach to benchmarking AI energy.
\toolname{}, the GB10Bench dataset and a reproducible leaderboard let others trace each score to its attempts and repeat the study on their own GB10 systems.

\end{abstract}
\section{Introduction}
\label{sec:intro}

The NVIDIA GB10 brings an Arm CPU, a Blackwell GPU and 128~GB of shared memory to a desktop system, so one machine can run a large language model and the agent that uses it.
The same chip powers the NVIDIA DGX Spark and systems from seven other manufacturers~\cite{nvidia2025spark}.
These systems also offer an unusual opportunity to study the energy of language model inference and agentic workflows.
On our GB10 system, an Acer Veriton GN100, the same execution can be observed through fifteen energy and power readings, from the internal board input down to the individual CPU clusters (Section~\ref{sec:background}).

Running AI workloads on such a machine involves choosing a model, a numeric precision, a workflow (a single model call or an agent), and a serving engine.
Comparing these choices requires deciding both what part of the machine to measure and what to count as useful work.
Energy benchmarks often report GPU energy alone~\cite{chung2025mlenergy}.
On the GB10, this leaves out the energy of the CPU and the rest of the package.
The choice of accounting unit presents a second problem.
Energy per token or per request can include failed attempts, but its denominator does not account for whether the answer was correct.
Energy per successful goal accounts for both failed attempts and incorrect answers by dividing the total energy spent on all attempts of the judged goals by the number of goals answered correctly~\cite{panigrahy2026epg}.

The GB10 exposes readings at different hardware boundaries as well as multiple readings of the same hardware.
This allows us to ask three questions.
How much of the energy of an AI goal does each reading capture?
How closely do readings of the same hardware agree over the same task window?
Can the choice of reading change the conclusions of an energy benchmark?

Our measurements of \val{nGoals} AI goals on the GN100 show why these questions matter.
Even for the GPU alone, NVIDIA's Data Center GPU Manager (DCGM) reported \val{dcgmPctLo} to \val{dcgmPctHi}\% of the energy recorded by the firmware GPU counter across configurations.
The choice of reading also changed a serving engine comparison.
For Mistral 7B single calls, moving from the first vLLM session to SGLang raised GPU energy per successful goal by \val{rdEngGpuUp}\% while chip energy changed by less than 0.1\%, because CPU energy fell by \val{rdEngCpuDown}\% in a session whose CPU power drifted.
A GPU reading alone would report an engine cost that the whole chip does not show (Sections~\ref{sec:trust} and~\ref{sec:benchmark}).

\begin{figure*}[t]
\centering
\includegraphics[width=\textwidth]{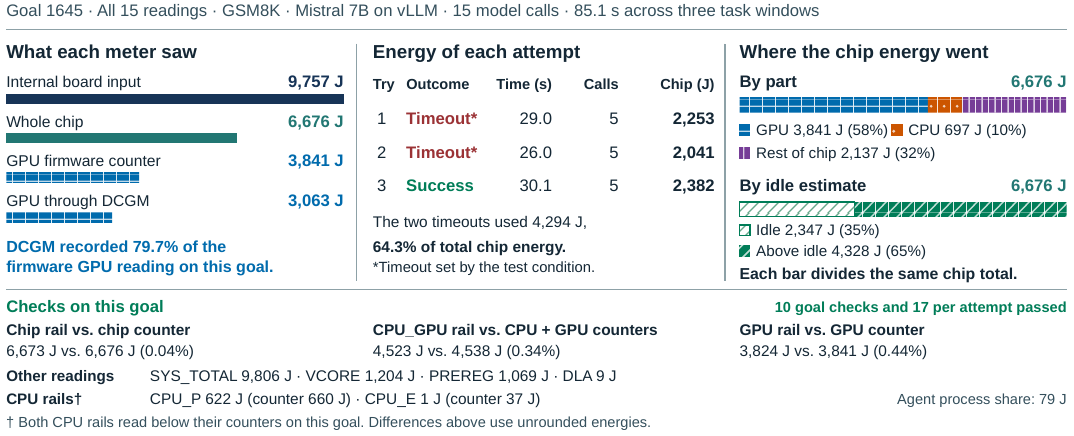}
\caption{One AI goal through all fifteen readings. Goal \val{exGoalId} required three attempts after two induced timeouts. The panels compare energy across readings and attempts, and show two breakdowns of chip energy, by component and by idle and above-idle energy. The bottom panel compares overlapping readings. Time between attempts is excluded.}
\label{fig:goal}
\end{figure*}

The accounting unit matters as well.
In our retry experiment (Figure~\ref{fig:goal}), an agent solved a math word problem on its third attempt after two induced timeouts.
The three attempts used \val{exPkgJ}~J of chip energy, \val{exGoalOverSuccessX} times that of the successful attempt alone.
Across \val{nWfCfgs} configurations, an agent used \val{wfXLo} to \val{wfXHi} times as much chip energy per successful goal as a single call, at nearly the same energy per output token.

We address these questions with the Agentic LLM Energy Measurement System (\toolname{}), a measurement tool, and GB10Bench~\cite{gb10benchsite,gb10benchdata}, an open benchmark of \val{nModels} models on \val{nTasks} tasks run as single calls and as agents.
We know of no other tool that combines all fifteen readings to report energy per successful goal (Section~\ref{sec:background}).
Other GB10 owners can repeat the procedure on their systems and examine which findings carry over.

We make four contributions.

\begin{enumerate}
\item \textbf{\toolname{}, a measurement tool for AI goals.}
It collects fifteen readings over each attempt, accounts for failures and retries, checks energy consistency and record integrity, and traces goal energy to individual attempts, phases and model calls (Section~\ref{sec:software}).
\item \textbf{A guide to the fifteen GB10 readings.}
We identify which readings overlap, how much energy each captures, and which combinations account for package energy (Section~\ref{sec:readings}).
\item \textbf{An assessment of measurement reliability.}
The median difference between the chip rail and the package counter fell from \val{trustLtHalf}\% for attempts shorter than half a second to \val{trustGeSixteen}\% for attempts lasting at least 16~s.
The readings also exposed faulty records and session drift (Section~\ref{sec:trust}).
\item \textbf{GB10Bench, an open benchmark of AI goal energy.}
It covers \val{nModels} models and \val{nTasks} tasks in two workflows and compares models, precisions, workflows and serving engines.
A reproducible leaderboard reports energy per submitted, completed and successful goal and traces every score to its attempts (Section~\ref{sec:benchmark})~\cite{gb10benchsite,gb10benchdata}.
The released dataset, including the raw rail, counter and DCGM samples, also supports energy prediction and studies of the readings.
\end{enumerate}
\section{Background and Related Work}
\label{sec:background}
\label{sec:platform}
\label{sec:related}

\subsection{The GB10 and its fifteen readings}
The GB10 connects an Arm CPU to a Blackwell GPU through NVLink-C2C~\cite{gb10link}.
The CPU has ten performance cores (CPU\_P) and ten efficiency cores (CPU\_E).
Both processors share 128~GB of LPDDR5X memory~\cite{nvidia2025sparkhw}.
The Acer Veriton GN100 also includes a ConnectX-7 network interface, Wi-Fi, an NVMe SSD and USB ports~\cite{acerGN}.
We use the internal DC\_INPUT reading as the board boundary.
It excludes conversion losses in the external power supply; we did not measure power at the wall (Section~\ref{sec:limits}).

\begin{figure}[t]
\centering
\includegraphics[width=\columnwidth]{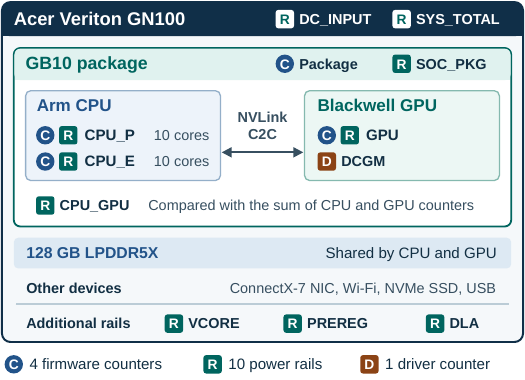}
\caption{The fifteen readings used on the Acer Veriton GN100.
The boxes group readings by measurement scope.
We compare CPU\_GPU with the sum of the two CPU counters and the GPU counter.
The physical supply paths remain unverified.}
\label{fig:board}
\end{figure}

Figure~\ref{fig:board} groups the readings by source and scope.
An open driver exposes firmware data from the System Power Budget Manager (SPBM)~\cite{sparkhwmon2026}.
We use four cumulative energy counters for the package, GPU and two CPU clusters, and sample ten power rails about every \val{railMs}~ms.
NVIDIA's Data Center GPU Manager (DCGM) supplies a separate cumulative GPU energy reading~\cite{dcgmField}.
We compare readings over the same window to assess their agreement, including the package counter and the SOC\_PKG rail.
Section~\ref{sec:readings} reports the observed relationships.

\subsection{Checking built-in energy readings}
Prior studies examined short-interval measurements with Intel RAPL~\cite{haehnel2012rapl} and NVIDIA GPU sensors~\cite{burtscher2014k20,yang2024parttime}.
Researchers also compared internal readings with external meters on Intel servers~\cite{hackenberg2013ispass,khan2018rapl}, IBM POWER9~\cite{troepgen2023power9} and Grace Hopper~\cite{velten2026gh200}.
McDaniel et al.\ studied sensor response on AMD MI250X and MI300A systems~\cite{mcdaniel2026amd}.
Scogland et al.\ identified the importance of both measurement duration and system coverage~\cite{scogland2014methodology}.
On the GB10 we measure how agreement between internal readings varies with attempt duration.
Close agreement shows that two readings are consistent; confirming their accuracy would need an external meter (Section~\ref{sec:limits}).

\subsection{Energy benchmarking of AI workloads}
Studies of language model inference quantify GPU energy~\cite{samsi2023words}, compare models and serving settings using Zeus and ML.ENERGY~\cite{you2023zeus,chung2025mlenergy}, trace energy costs~\cite{joules2026}, evaluate quantization and serving engines~\cite{fernandez2025considerations} and predict efficiency analytically~\cite{sweetspot2026}.
MLPerf measures AC power at the wall~\cite{tschand2025mlperfpower}.
TokenPowerBench records GPU, node and system power and separates prefill from decode~\cite{niu2025tokenpowerbench}.
Luo et al.\ reported that GPU telemetry missed 41 to 45\% of system energy on a server with two Blackwell GPUs~\cite{luo2026agent}.

Panigrahy et al.\ defined energy per successful goal~\cite{panigrahy2026epg}, studied the cost of retries~\cite{panigrahy2026repeat}, described GB10 energy interfaces~\cite{panigrahy2026blindspot} and measured GPU memory traffic~\cite{panigrahy2026traffic}.
Li et al.\ measured cost per solved task for local agents~\cite{li2026agents}.
Yang and Armour included DGX Spark in a comparison of inference platforms~\cite{yang2026inference}.
These studies show that the measured hardware boundary changes the energy reported for AI workloads, but leave open whether two readings that report very different energies still lead to the same deployment decision.
We hold the attempts, tasks and verified outcomes fixed and compare both the ranking of configurations and the size of their energy differences across the GB10 readings.

\section{Measuring Goal Energy with \toolname{}}
\label{sec:software}

\subsection{From attempts to goals}
A goal is one submitted task.
In the single-call workflow, the model answers it in one call; in the agentic workflow, an attempt may include several model and tool calls.
If an attempt fails, a retry counts as another attempt at the same goal.
A goal completes when the workflow returns a result, and it succeeds when that result passes the task's fixed correctness check, such as an exact match, a numeric tolerance, or a program test, so no model judges another model.

\toolname{} gives each attempt its own task window, from the start of its work at $t_0$ to its end at $t_1$, including any time spent waiting for a model, a tool or the network.
The energy of a goal is the sum of the task energy of all its attempts, failed attempts included.
Setup, closing and the intervals between attempts are excluded from goal energy.

We use the three goal energy metrics of Panigrahy et al.~\cite{panigrahy2026epg}.
Let $G$ be the set of submitted goals, $J \subseteq G$ the goals with a fixed correctness check, and $E(S)$ the total task energy of all attempts of the goals in a set $S$.
If $N$ goals were submitted, $N_c$ completed, and $N_s$ passed the correctness check, then
\[
\mathrm{EpG}=\frac{E(G)}{N}, \qquad \mathrm{EpCG}=\frac{E(G)}{N_c}, \qquad \mathrm{EpSG}=\frac{E(J)}{N_s}.
\]
EpSG is the energy per successful goal.
\toolname{} computes them from each GB10 reading over the same attempt windows.
A wrong answer adds energy to $E(J)$ without increasing $N_s$, and a goal that succeeds after several attempts counts once in $N_s$ while all its attempts add to $E(J)$.
We compute each metric separately for chip and board energy and report it as undefined when its denominator is zero.

\subsection{The energy of an attempt}
\textbf{Step 1: energy of each reading.}
\toolname{} obtains the energy of a reading over the window $[t_0, t_1]$ by one of two methods.
The \emph{counter method} takes the change in a cumulative firmware energy counter $C(t)$ over the window,
\begin{equation}
E_{\mathrm{counter}} = C(t_1) - C(t_0).
\label{eq:counter}
\end{equation}
The \emph{rail method} integrates sampled power over the window.
With $P_k$ the power of sample interval $k$ and $\Delta t_k$ its duration inside the window, the energy is
\begin{equation}
E_{\mathrm{rail}} = \textstyle\sum_k P_k\,\Delta t_k .
\label{eq:rail}
\end{equation}
For example, a 50~W reading contributes 1.5~J when 30~ms of its 100~ms interval falls inside the task window, assuming constant power within the interval.
For DCGM, \toolname{} combines the two methods.
It subtracts successive counter values to obtain the energy $\Delta C_k$ of each sample interval of duration $T_k$, then applies Eq.~\eqref{eq:rail} using the average power $P_k=\Delta C_k/T_k$.
How often we sample a reading differs from how often the device refreshes it; Section~\ref{sec:trust} shows what this means for short windows.

\textbf{Step 2: split by component.}
\toolname{} adds the energy of the two CPU clusters, $E_{\mathrm{CPU}} = E_{\mathrm{CPU\_P}} + E_{\mathrm{CPU\_E}}$.
The rest of the chip has no counter of its own, so its energy is
\begin{equation}
E_{\mathrm{rest}} = E_{\mathrm{package}} - E_{\mathrm{GPU}} - E_{\mathrm{CPU}}.
\label{eq:rest}
\end{equation}

\textbf{Step 3: idle baseline.}
Before each batch, \toolname{} records three idle windows of 30~s with the model loaded and the machine in the same state.
For each reading we take the mean $\mu$ and standard deviation $\sigma$ of the three window averages and use $P_{\mathrm{idle}}=\mu-2\sigma$ as its baseline.
For an attempt of duration $T$ and measured energy $E$, the idle energy is $P_{\mathrm{idle}}T$ and the energy above idle is $E-P_{\mathrm{idle}}T$.
All benchmark comparisons use gross energy and are therefore independent of the idle baseline; the leaderboard~\cite{gb10benchsite} also reports dynamic and attributed energy per goal.

Figure~\ref{fig:goal} shows both decompositions of the same chip energy, by component and into idle and above-idle energy.
Adding the two decompositions would count the same energy twice.

\subsection{Energy checks, record integrity and goal reports}
\toolname{} checks each goal against 10 laws (7 on accounting, 3 on success) and each run against 17 (6 on idle, dynamic and attributed energy, 7 on components and rails, 2 on board energy, 2 on timing).
\textbf{Accounting checks} verify that $E(G)=\sum_i E_i$ over the attempts of a goal, $E_{\mathrm{pkg}}=E_{\mathrm{CPU}}+E_{\mathrm{GPU}}+E_{\mathrm{rest}}$, and $E=E_{\mathrm{idle}}+E_{\mathrm{dyn}}$ for each reading.
They also verify that each successful goal completed and has a recorded correctness criterion.
\textbf{Measurement checks} compare independent readings over the same task window: $E_{\mathrm{SOC\_PKG}}\approx E_{\mathrm{pkg}}$, $E_{\mathrm{CPU\_GPU}}\approx E_{\mathrm{CPU}}+E_{\mathrm{GPU}}$ and $E_{\mathrm{board}}\geq E_{\mathrm{pkg}}$.
\textbf{Timing checks} verify that $T_{\mathrm{phase}}\leq T_{\mathrm{task}}$ and $T_{\mathrm{call}}\leq T_{\mathrm{task}}$.
These checks assess internal consistency.
We keep records that disagree, and when a record is unusable we state the reason and which analyses leave it out.

The command \toolcmd{}~\texttt{validate energy} runs the energy checks over a measurement store.
A second command, \toolcmd{}~\texttt{validate integrity}, checks that every run has all its readings, that samples cover the task window, that goals, attempts, runs and trace spans link correctly, and that energy accounting agrees across aggregation levels.

\toolname{} also writes a report for each goal that a reader can open in a browser.
It shows every reading it recorded for each attempt, the component and idle decompositions, the energy and, where recorded, the GPU memory traffic of each model call, the duration and energy of each agent phase, and the result of every check; Figure~\ref{fig:goal} was drawn from one such report.
GB10Bench publishes a report for every one of the \val{nGoals} kept goals and links each leaderboard row to the reports behind it.\footnote{\url{https://gb10energybench-collab.github.io/gb10-ai-energy-bench/\#leaderboard}}

\section{Experimental Design and Workloads}
\label{sec:campaign}

\begin{table*}[t]
\centering
\caption{Main campaign configurations after the exclusions. Correct: share of judged goals answered correctly; median window: median task duration; measured: total task time. Some configurations repeated part of the suite.}
\label{tab:campaign}
\footnotesize
\setlength{\tabcolsep}{2.5pt}
\rowcolors{2}{white}{blue!6}
\begin{tabular}{lllrrrrrr}
\toprule
Engine & Model & Precision & Single-call goals & Agent goals & Judged goals & Correct (\%) & Median window (s) & Measured (min) \\
\midrule
vLLM & IBM Granite 3.3 8B & bf16 & 56 & 56 & 66 & 65 & 53.1 & 170 \\
vLLM & Mistral 7B & bf16 & 145 & 144 & 179 & 60 & 32.5 & 333 \\
vLLM & Mistral Small 3.2 24B 2506 & bf16 & 83 & 83 & 106 & 75 & 131.9 & 870 \\
vLLM & Qwen3 30B A3B 2507 & FP8 & 56 & 56 & 66 & 67 & 18.8 & 58 \\
vLLM & Qwen3 4B 2507 & FP8 & 57 & 57 & 68 & 76 & 16.5 & 62 \\
vLLM & Qwen3 4B 2507 & bf16 & 56 & 56 & 68 & 75 & 31.7 & 112 \\
vLLM & gpt-oss 20B & MXFP4 & 57 & 57 & 68 & 68 & 22.0 & 79 \\
SGLang & Mistral 7B & bf16 & 171 & 171 & 204 & 57 & 35.9 & 398 \\
\midrule
Total & & & 681 & 680 & 825 & 65 & 34.1 & 2,081 \\
\bottomrule
\end{tabular}

\end{table*}

All experiments ran on one Acer Veriton GN100, a GB10 system with 128~GB of shared memory.
We measured \val{nGoals} goals in six studies.
Each goal has one or more attempts, each with its own task window; the \val{nGoals} goals made \val{figThreeN} attempts.
Sections~\ref{sec:readings} and~\ref{sec:trust} compare readings over attempts, and Section~\ref{sec:benchmark} reports energy per goal, summed over its attempts.
The main campaign (\val{nGoalsMain} goals) compares deployment choices, a controlled retry experiment (\val{nGoalsRetry} goals) tests the accounting of failed attempts, and a later rerun of Mistral 7B on vLLM (\val{nGoalsRerun} goals) tests whether an engine comparison depends on the serving session.
Pilot, pause and GPU calibration runs (\val{nGoalsPilot}, \val{nGoalsPause} and \val{nGoalsCalib} goals) add observations of the readings.
Sections~\ref{sec:readings} and~\ref{sec:trust} draw on all six studies, and the leaderboard of Section~\ref{sec:benchmark} uses only the main campaign.

\subsection{Main benchmark campaign}
The main campaign ran \val{nTasks} tasks in \val{nTaskCategories} categories, including extraction, question answering, reasoning and code generation, each as a single model call and as an agent that could plan, use tools and make several model calls.
It varied four deployment choices: the model on vLLM, the precision of Qwen3 4B (bf16 and FP8), the workflow, and the serving engine for Mistral 7B (vLLM and SGLang).
Table~\ref{tab:campaign} lists its configurations.

\subsection{Controlled retries and session rerun}
To test whether \toolname{} charges failed attempts to the right goal, a separate experiment ran \val{nRetryTasks} tasks in both workflows under three conditions that made the first one, two or three agent attempts time out.
Its \val{nRetryGoals} agent goals took \val{nRetryAttempts} attempts, up to \val{maxAttempts} for one goal, and Figure~\ref{fig:goal} shows one of them.
During the first vLLM session of Mistral 7B, CPU power rose while the model and its speed stayed the same, so an engine comparison against that session could reflect the session rather than the engine.
To test this, we reran \val{nGoalsRerun} of its goals on vLLM later; both sessions are kept, the first is flagged, and Section~\ref{sec:trust} compares them.

\subsection{Serving and generation settings}
We sent one request at a time, so that all energy in a task window belongs to a single goal.
Every vLLM configuration used \texttt{gpu\_memory\_utilization} 0.50, \texttt{max\_num\_seqs} 4 and \texttt{max\_model\_len} 32,768, and every call could generate at most \val{cfgMaxTokens} output tokens.
Single calls and agent steps used temperature \val{cfgTemp}, and the agent's planning call used \val{cfgPlanTemp}.
These settings come from the released configuration.

\subsection{Exclusions and correctness}
We left out \val{nExcludedGoals} goals whose model server was unreachable or whose rail records failed \toolname{}'s checks for overlapping samples or long gaps (Section~\ref{sec:trust}), so that chip and board energy always cover the same goals.
For \val{nToolTasks} tasks, a configuration fault gave the agents no tools; their \val{nToolGoals} agent goals in the main campaign are kept and flagged.
These tasks judge success by completion alone, without a fixed correctness check, so their goals contribute to EpG and EpCG but not to EpSG.
A fixed correctness check existed for \val{nJudgedGoals} of the \val{nGoals} goals (\val{nJudgedPct}\%).

\section{Characterizing the Fifteen Readings}
\label{sec:readings}

\begin{table*}[t]
\centering
\caption{Fifteen GB10 readings and one derived quantity on the Acer GN100. Idle and load are medians of window-average power for windows longer than 4~s, over the kept attempts of all six studies (Section~\ref{sec:campaign}).}
\label{tab:guide}
\footnotesize
\setlength{\tabcolsep}{4pt}
\begin{tabular}{lllrrp{6.0cm}l}
\toprule
Scope & Reading & Source & Idle (W) & Load (W) & Observed relationship & Interpretation or use \\
\midrule
Board & DC\_INPUT & Rail & \val{idleBoardW} & \val{boardW} & \val{boardMinusChipLo}--\val{boardMinusChipHi}~W above package across configurations & Board energy \\
 & SYS\_TOTAL & Rail & \val{idleSysW} & \val{sysW} & Median offset of $+$\val{sysAboveDcW}~W from DC\_INPUT & Board cross-check \\
\midrule
\rowcolor{blue!6}Package & Package & Counter & \val{idleChipW} & \val{chipW} & Includes CPU, GPU and rest-of-chip energy & Chip energy \\
\rowcolor{blue!6} & SOC\_PKG & Rail & \val{idleSocW} & \val{socW} & \val{trustGeSixteen}\% median absolute gap at $\geq 16$~s & Package cross-check \\
\midrule
GPU & GPU & Counter & \val{idleGpuW} & \val{gpuW} & \val{gpuWLo}--\val{gpuWHi}~W across configurations & GPU energy \\
 & GPU & Rail & \val{idleGpuRailW} & \val{gpuRailW} & \val{gpuRailDiffPct}\% vs.\ GPU counter & GPU power over time \\
 & DCGM & Driver & \val{idleDcgmW} & \val{dcgmW} & \val{dcgmPctLo}--\val{dcgmPctHi}\% of GPU counter energy & DCGM comparisons \\
\midrule
\rowcolor{blue!6}CPU and GPU & CPU\_GPU & Rail & \val{idleCgW} & \val{cgW} & \val{cgDiffPct}\% vs.\ summed CPU and GPU counters & Combined energy check \\
\rowcolor{blue!6}CPU & CPU\_P & Counter & \val{idleCpuPCntW} & \val{cpuPCntW} & Larger of the two cluster medians & Performance-core energy \\
\rowcolor{blue!6} & CPU\_P & Rail & \val{idleCpuPRailW} & \val{cpuPRailW} & Power rose in one vLLM session & Session drift \\
\rowcolor{blue!6} & CPU\_E & Counter & \val{idleCpuECntW} & \val{cpuECntW} & Higher median than the CPU\_E rail & Efficiency-core energy \\
\rowcolor{blue!6} & CPU\_E & Rail & \val{idleCpuERailW} & \val{cpuEW} & Near zero under load & Low-power discrepancy \\
\midrule
Other rails & VCORE & Rail & \val{idleVcoreW} & \val{vcoreW} & $R^2=\val{vcoreRestRsq}$ vs.\ rest-of-chip power & Rest-of-chip comparison \\
 & PREREG & Rail & \val{idlePreregW} & \val{preregW} & $R^2=\val{preregRestRsq}$ vs.\ rest-of-chip power & Rest-of-chip comparison \\
 & DLA & Rail & \val{idleDlaW} & \val{dlaW} & Same rounded idle and load medians & No separate DLA test \\
\midrule
\rowcolor{blue!6}Rest of chip & Rest of chip & Derived & \val{idleRestW} & \val{restW} & \val{restWLo}--\val{restWHi}~W across configurations & Package minus CPU and GPU \\
\bottomrule
\end{tabular}
\par\smallskip
\parbox{\textwidth}{\footnotesize Counters report firmware energy. Signed percentages are median per-window differences relative to the indicated counters. Configuration ranges use summed energy divided by summed duration, or summed DCGM energy divided by summed GPU counter energy. Overlapping readings must not be added.}
\end{table*}

Table~\ref{tab:guide} lists what each reading recorded over the kept attempts of all six studies (Section~\ref{sec:campaign}).
Power is task energy divided by task duration, as a median over attempts longer than 4~s, and idle values come from the idle measurements before each batch.

\subsection{Board energy and its relation to chip energy}
Median power was \val{boardW}~W at DC\_INPUT and \val{chipW}~W at the package, below the \val{specPsuW}~W power supply and the \val{specTdpW}~W chip rating~\cite{nvidia2025sparkhw}.
Board power follows chip power closely; a least-squares line through the attempts gives
\begin{equation}
P_{\mathrm{board}} \approx \val{boardSlope}\,P_{\mathrm{chip}} + \val{boardConstW}~\mathrm{W},
\label{eq:board}
\end{equation}
and the middle 90\% of attempts lie within \val{boardFitLoW} to \val{boardFitHiW}~W of this line (Fig.~\ref{fig:readings}A).
Both coefficients are fitted to our attempts, not taken from a specification; the intercept extrapolates to zero chip power, far below the measured range, so it is not the power of the other board parts.
The middle 90\% of package powers spanned \val{chipWLo} to \val{chipWHi}~W; within this range a lab that reads only the chip can estimate the board power of this machine with Eq.~\eqref{eq:board}.
SYS\_TOTAL tracks DC\_INPUT, reading a median \val{sysAboveDcW}~W higher, so the two are two views of the same board power; adding them would give more power than the supply can deliver.

\subsection{Agreement among the three GPU readings}
\begin{figure*}[t]
\centering
\includegraphics[width=\textwidth]{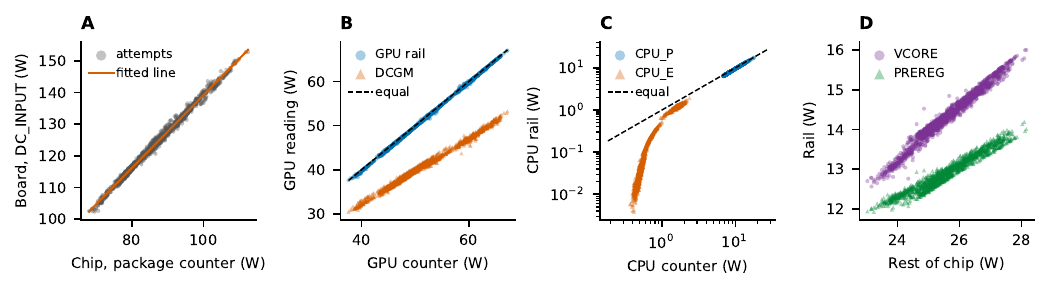}
\caption{Average power of the readings over the task window of the \val{figTwoN} of the \val{figThreeN} attempts that lasted longer than 4~s with all readings present, one panel per subsection. (A) Board power follows chip power along a straight line. (B) The GPU rail matches the GPU counter, while DCGM reads a nearly fixed share lower. (C) The CPU\_E rail reads far below its counter; both axes are logarithmic. (D) VCORE and PREREG follow the rest of the chip. Dashed lines mark equal readings. Power is task energy divided by task duration.}
\label{fig:readings}
\end{figure*}

The GPU has three readings: the firmware counter, the GPU rail, and DCGM, the reading most NVIDIA tools report.
The GPU rail follows the counter closely, with a median difference of \val{gpuRailDiffPct}\% (Fig.~\ref{fig:readings}B).
DCGM reads lower: summed over each configuration, it reports \val{dcgmPctLo} to \val{dcgmPctHi}\% of the counter.
The gap is a nearly fixed share of GPU power, not a fixed number of watts, so it grows as GPU power grows (Fig.~\ref{fig:readings}B).
To separate sampling from coverage, we ran a steady 60~s GPU load after the campaign and read DCGM 4.7.1 (field 156, updated every 100~ms), NVIDIA's NVML energy counter and the firmware counter at the same instants.
DCGM matched NVML within \val{dcgmTestNvmlDiffPct}\%, and both recorded \val{dcgmTestLoadPct}\% of the firmware counter, so the gap lies between NVIDIA's driver telemetry and the firmware counter, not in DCGM or its sampling; its physical source remains open (Table~\ref{tab:dcgmtest}).
The gap grew from \val{dcgmTIdleAGap}~W at idle to \val{dcgmTLoadGap}~W under load, so the missing energy scales with GPU activity; across the campaign DCGM read a nearly fixed share of the firmware counter, \val{dcgmPctLo} to \val{dcgmPctHi}\%, so a proportional correction fits where a constant offset does not.

\begin{table}[t]
\centering
\caption{Steady load test: mean power (W) and ratios over each phase.
Gap is the firmware GPU counter minus NVML.}
\label{tab:dcgmtest}
\footnotesize
\rowcolors{2}{white}{blue!6}
\setlength{\tabcolsep}{2.5pt}
\begin{tabular}{@{}lccccc@{}}
\toprule
Phase & Counter & NVML & Gap & NVML/Counter & DCGM/NVML \\
\midrule
Idle before & \val{dcgmTIdleAFw} & \val{dcgmTIdleANvW} & \val{dcgmTIdleAGap} & \val{dcgmTIdleANv} & \val{dcgmTIdleADc} \\
Load & \val{dcgmTLoadFw} & \val{dcgmTLoadNvW} & \val{dcgmTLoadGap} & \val{dcgmTLoadNv} & \val{dcgmTLoadDc} \\
Idle after & \val{dcgmTIdleBFw} & \val{dcgmTIdleBNvW} & \val{dcgmTIdleBGap} & \val{dcgmTIdleBNv} & \val{dcgmTIdleBDc} \\
\bottomrule
\end{tabular}
\end{table}
Two labs that measure the same work, one with DCGM and one with the counter, would therefore publish GPU energy about one fifth apart.
This range holds for totals over many attempts on the tested configurations; the data shows the size of the gap, not which reading is closer to the true GPU energy.

\subsection{Energy of the two CPU clusters}
The GB10 reports energy separately for its ten performance cores (CPU\_P) and its ten efficiency cores (CPU\_E), both as firmware counters and as rails.
Their combined energy divided by attempt duration gives a median CPU power of \val{cpuW}~W.
Keeping them separate shows where a change happened: in the first vLLM session of Mistral 7B, median CPU\_P rail power rose from \val{driftCpuStartW}~W in the first hour to \val{driftCpuEndW}~W later, while the model stayed the same (Section~\ref{sec:trust}).
At low power the two kinds of reading disagree.
The CPU\_E rail read a median of \val{cpuEW}~W over the measured attempts, while the CPU\_E counter read \val{cpuECntW}~W (Fig.~\ref{fig:readings}C).
For the goal in Fig.~\ref{fig:goal}, the CPU\_E counter recorded \val{exCpuEJ}~J and the CPU\_E rail \val{exCpuERailJ}~J.
The CPU\_GPU rail still matches the sum of the CPU and GPU counters, with a median difference of \val{cgDiffPct}\%, so agreement at a combined boundary can coexist with a large gap for one cluster; we therefore use the counters for the energy of each cluster.
After idle subtraction, CPU energy was below zero in \val{sglangNegPct}\% of SGLang attempts and \val{vllmNegPct}\% of vLLM attempts.
A negative value means the CPU drew less energy during the task than its idle measurement predicted for the same time, so we report gross CPU energy, as Fig.~\ref{fig:goal} does.

\subsection{Energy outside the CPU and GPU}
The rest of the chip is the package counter minus the GPU and both CPU counters: the energy of the chip outside its cores.
At idle it draws \val{idleRestW}~W of the \val{idleChipW}~W of the chip.
Over the measured attempts it stayed between \val{restWLo} and \val{restWHi}~W across configurations, about \val{restAboveIdleW}~W above idle, while GPU power ranged from \val{gpuWLo} to \val{gpuWHi}~W.
A subtraction like this usually has no independent check, but two rails follow it: across attempts, VCORE power tracks rest of chip power with $R^2=\val{vcoreRestRsq}$ and PREREG with $R^2=\val{preregRestRsq}$, while VCORE tracks the two CPU rails with only $R^2=\val{vcoreCpuRsq}$ (Fig.~\ref{fig:readings}D).
This shows an association, not what those rails supply.
Together, the CPU\_GPU, VCORE and PREREG rails come to \val{treeSumPct}\% above SOC\_PKG at the median, with the middle 90\% of attempts between \val{treeSumLoPct} and \val{treeSumHiPct}\%.

Because the rest of the chip draws power for as long as an attempt runs, its energy grows with the length of an answer even when GPU power hardly changes.
For the goal in Fig.~\ref{fig:goal}, the successful attempt ran \val{exExtraS}~s longer than the second timeout and used \val{exExtraPkgJ}~J more chip energy, of which \val{exExtraRestJ}~J came from the rest of the chip.

\section{Reliability of the Readings: Short Windows, Faulty Records, and Session Drift}
\label{sec:trust}

A reliable energy comparison needs readings that agree over the task window, sample records that are intact, and a machine that stays comparable across a session.
The checks of Section~\ref{sec:software} found no accounting error: all \val{chkGoalN} kept goal energies equalled the sum of their attempt energies.
Among the \val{chkRailPkgN} attempts longer than 4~s, the SOC\_PKG rail differed from the package counter by at least 1\% on \val{chkRailPkgFlag} attempts, and the CPU\_GPU rail differed from the CPU and GPU counters by at least 1\% on \val{chkCgFlag}.
Rail sample gaps longer than 1~s occurred on \val{chkGapFlag} of \val{chkGapN} kept attempts.
Each condition failed somewhere in the campaign, and each failure called for a different response.

\subsection{Window duration and benchmark agreement}
\begin{figure*}
\centering
\includegraphics[width=\textwidth]{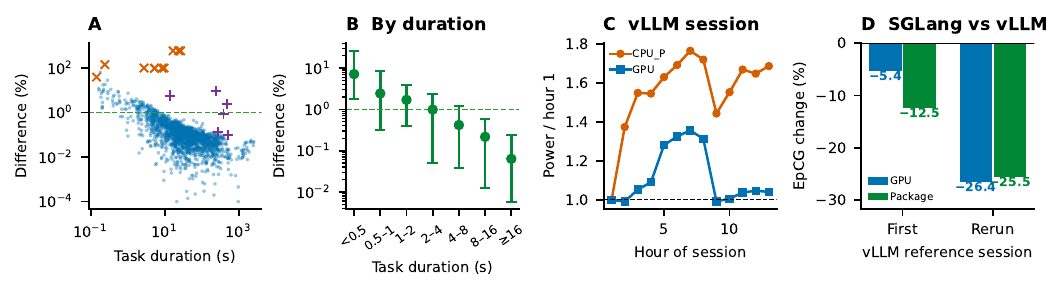}
\caption{Trust of the readings.
(A) Difference between the SOC\_PKG rail and the package counter against task duration for each kept attempt (blue dots); orange crosses: excess rail samples; purple plus signs: rail gaps.
(B) Median and 5th to 95th percentile of that difference per duration band.
(C) Hourly median CPU\_P and GPU power in the first vLLM session of Mistral 7B, relative to its first hour.
(D) Change in energy per completed goal from vLLM to SGLang on the \val{engEpcgKeys} shared Mistral 7B task and workflow pairs, against the first vLLM session and the later rerun; blue: GPU counter, green: package counter, below zero: SGLang used less.
Green dashed lines mark the 1\% check.}
\label{fig:trust}
\end{figure*}

We compared the energy from the SOC\_PKG rail with the change in the package counter over the same task window, taking the absolute difference as a percentage of the counter.
The median difference fell from \val{trustLtHalf}\% for attempts shorter than 0.5~s to \val{trustOneTwo}\% at 1 to 2~s, \val{trustFourEight}\% at 4 to 8~s, and \val{trustGeSixteen}\% at 16~s or longer (Fig.~\ref{fig:trust}B).
On a short attempt, one rail sampling interval can span much of the task window, and the counter and the rail can refresh at different times.
The comparison therefore shows how closely the two methods agree at each length, not which one is closer to the true energy, so for windows below a second we report the agreement rather than a corrected value.
DCGM scatters more on short windows: below 1~s, the middle 90\% of attempts had a DCGM to GPU counter ratio between \val{dcgmShortLo} and \val{dcgmShortHi}\%.

What matters to a benchmark is whether these differences change the number it publishes.
For each leaderboard row, we computed chip energy per successful goal twice, from the package counter and from the SOC\_PKG rail, over the same goals and attempts.
The two values differed by a median of \val{lbRailPct}\% and at most \val{lbRailMaxPct}\%, and attempts shorter than 1~s moved any row by at most \val{lbRailShortPts} percentage points, so large disagreement on individual short attempts leaves the published scores nearly unchanged.

\subsection{Detecting overlapping and missing rail records}
Rail records can break in two ways that removing short attempts would not catch, but two readings of the same chip expose.
We flagged \val{nDupRuns} attempts whose rail sample count exceeded 1.5 times the count expected from their duration and sampling interval; on these the SOC\_PKG rail reported up to \val{dupRatio} times the package counter.
Attempt \val{dupExId}, for example, held \val{dupExN} samples where its \val{dupExS}~s allow about \val{dupExExpected}, and its rail gave \val{dupExRailJ}~J against \val{dupExPkgJ}~J from the counter.
In all but one, samples arrived several times faster than the interval each claimed, so overlapping samples counted the same power more than once, consistent with several samplers recording at once in our collector rather than a sensor fault; the other attempt lasted under a second.
Removing short attempts alone would have kept these attempts; the comparison of two chip readings found them.
A second kind of fault is a rail that stops reporting: \val{nGapRuns} attempts had a gap of more than \val{gapLimitS}~s between rail samples, up to \val{gapMaxS}~s, against the usual \val{railMs}~ms.
We left the goals of both kinds out of every result and mark their attempts in Fig.~\ref{fig:trust}A.

\subsection{Session drift and serving engine comparisons}
In the first vLLM session of Mistral 7B, median CPU\_P rail power rose from \val{driftCpuStartW}~W in the first hour to \val{driftCpuEndW}~W in the highest later hour, while median GPU power stayed between \val{driftGpuLoW} and \val{driftGpuHiW}~W (Fig.~\ref{fig:trust}C).
Over the same hours, the CPU power attributed to the agent process, an estimate rather than a direct reading, rose from \val{driftAgentStartW} to \val{driftAgentEndW}~W, and the recorded memory of that process grew from \val{memStartGB} to \val{memPeakGB}~GB; no later session exceeded \val{memOtherMaxGB}~GB.
The memory growth shows that the session changed; it does not show what caused the power rise.
A GPU reading alone would not have shown the change.

The choice of vLLM session changed the comparison with SGLang.
Too few shared tasks of the rerun had a fixed correctness check for energy per successful goal, so we compare energy per completed goal on the \val{engEpcgKeys} task and workflow pairs that SGLang and both vLLM sessions ran, each completing nearly all its goals.
Against the first session, SGLang used \val{engFirstPkgPct}\% less package energy per completed goal but only \val{engFirstGpuPct}\% less GPU energy.
Against the later session, both readings showed a similar saving: \val{engAnchorPkgPct}\% at the package and \val{engAnchorGpuPct}\% at the GPU (Fig.~\ref{fig:trust}D).
We therefore name the sessions compared whenever we report an engine saving.

\section{GB10Bench: How the Measurement Boundary Affects Deployment Decisions}
\label{sec:benchmark}

On the GN100, the firmware GPU counter captured \val{bxShareLo}--\val{bxShareHi}\% of package energy per successful goal across the 16 combinations of configuration and workflow.
Yet the GPU counter, DCGM, the package counter and board input ranked all eight configurations in the same order within each workflow.
The reading mattered for the size of the differences.
The two leading agents differed by \val{bxAgLeadGpu}\% on the GPU counter and \val{bxAgLeadBoard}\% at the board (Fig.~\ref{fig:workflow}A).

\subsection{Matched tasks and benchmark scores}
\begin{figure*}[t]
\centering
\includegraphics[width=\textwidth]{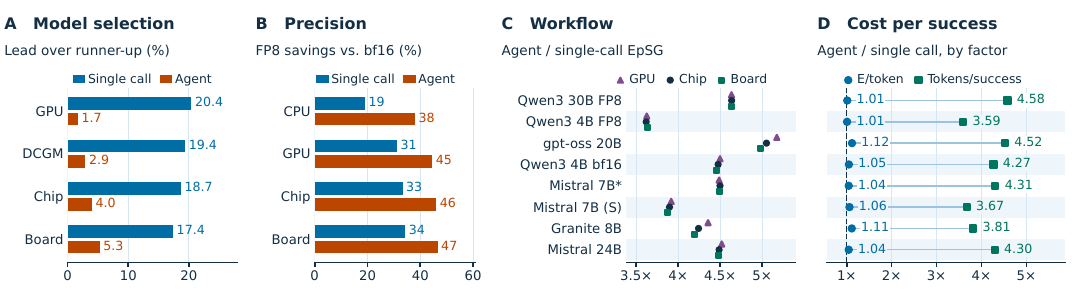}
\caption{GB10Bench on \val{bxJudged} judged tasks.
(A) How much less EpSG the best configuration used than the second best within the same workflow, at each reading: Qwen3 30B FP8 over Qwen3 4B FP8 among single calls, and Qwen3 4B FP8 over Qwen3 30B FP8 among agents.
(B) Qwen3 4B savings with FP8 relative to bf16.
(C) Agent-to-single-call EpSG ratios at three boundaries.
(D) Agent-to-single-call ratios of chip energy per output token and output tokens per success; their product gives the chip ratio in (C).
GPU denotes the firmware counter, (S) denotes SGLang and $^{*}$ marks the flagged vLLM session.}
\label{fig:workflow}
\end{figure*}

GB10Bench recomputes the scores of Section~\ref{sec:software} from each reading over the same attempt windows, holding the outcomes fixed.
The campaign submitted \val{campSub} goals; \val{campComp} completed, \val{campJud} could be judged by a fixed rule, and \val{campSucc} were correct.
The leaderboard covers the \val{nCommonTasks} tasks run by every configuration in both workflows.
For each task, we average energy, token counts and outcome indicators over repeated submissions before forming ratios of sums, so each task has equal weight.
EpSG and all panels of Fig.~\ref{fig:workflow} use the \val{bxJudged} judged tasks among them.
The \val{nToolInCommon} shared tasks affected by the tool fault lack fixed checks and enter only the all-task metrics.

\subsection{Model rankings and deployment choices}
Table~\ref{tab:levers} reports changes in correctness and energy.
Table~\ref{tab:leader} pairs the two workflows and orders configurations by single-call package EpSG.

\emph{Model selection.}
Across the \val{nModelCfgs} vLLM configurations, chip energy per successful goal for single calls ranged from \val{modelLinLoJ}~J for Qwen3 30B A3B to \val{modelLinHiJ}~J for Mistral Small 3.2 24B, a factor of \val{modelLinX}.
Qwen3 30B A3B FP8 had the lowest single-call package EpSG (\val{bxLinBestJ}~J), \val{bxLinLeadChip}\% below Qwen3 4B FP8 (\val{bxLinRunJ}~J).
For agents the order reversed: Qwen3 4B FP8 used \val{bxAgBestJ}~J per success and Qwen3 30B A3B FP8 used \val{bxAgRunJ}~J.
That \val{bxAgLeadChip}\% package gap lies below the 5\% threshold used in the category analysis, while the board gap of \val{bxAgLeadBoard}\% lies above it (Fig.~\ref{fig:workflow}A).

\emph{Precision.}
For Qwen3 4B, FP8 reduced single-call EpSG by \val{bxPrecLinCpu}\% on the CPU counters and \val{bxPrecLinGpu}\% on the GPU counter (Fig.~\ref{fig:workflow}B).
Package savings rose from \val{precLinChipPct}\% for single calls to \val{precAgChipPct}\% for agents.
The saving came from speed: a single call took \val{precLinTimeB}~s instead of \val{precLinTimeA}~s.

\emph{Workflow.}
Agent-to-single-call EpSG ratios ranged from \val{bxWfGpuLo} to \val{bxWfGpuHi} for the GPU, \val{bxWfChipLo} to \val{bxWfChipHi} for the package and \val{bxWfBoardLo} to \val{bxWfBoardHi} for the board (Fig.~\ref{fig:workflow}C).
To explain the package ratios, let $E$, $T$ and $S$ be the sums of task means for package energy, output tokens and success indicators on the judged tasks.
Then $E/S=(E/T)(T/S)$, which includes the energy and output tokens of unsuccessful attempts.
Agents generated \val{bxTpsLo}--\val{bxTpsHi} times as many tokens per success, while energy per token rose by \val{bxJtokLo}--\val{bxJtokHi}\% (Fig.~\ref{fig:workflow}D).

\begin{table}[t]
\centering
\caption{Effect of three deployment changes on matched tasks.
Correct: share of judged goals answered correctly, before $\to$ after.
Chip, Board: change in EpSG; negative values are savings.
The workflow row spans \val{nWfCfgs} configurations, so it gives the range of change in correctness (pp) and the agent-to-single-call EpSG ratio.}
\label{tab:levers}
\footnotesize
\setlength{\tabcolsep}{2pt}
\begin{tabular}{@{}>{\raggedright\arraybackslash}p{2.3cm}lrrr@{}}
\toprule
Change & Workflow & Correct & Chip & Board \\
\midrule
\rowcolor{blue!6}bf16 to FP8 (Qwen3 4B) & single call & \val{precLinSuccA}\% $\to$ \val{precLinSuccB}\% & \val{precLinChipChg}\% & \val{precLinBoardChg}\% \\
\rowcolor{blue!6} & agent & \val{precAgSuccA}\% $\to$ \val{precAgSuccB}\% & \val{precAgChipChg}\% & \val{precAgBoardChg}\% \\
\midrule
Single call to agent & \val{nWfCfgs} configs & \val{wfSuccLo} to $+$\val{wfSuccHi} pp & \val{wfXLo}--\val{wfXHi}$\times$ & \val{wfBXLo}--\val{wfBXHi}$\times$ \\
\midrule
\rowcolor{blue!6}vLLM$^{*}$ to SGLang (Mistral 7B) & single call & \val{engCampLinSuccA}\% $\to$ \val{engCampLinSuccB}\% & \val{engCampLinChg}\% & \val{engCampLinBoardChg}\% \\
\rowcolor{blue!6} & agent & \val{engCampAgSuccA}\% $\to$ \val{engCampAgSuccB}\% & \val{engCampAgChg}\% & \val{engCampAgBoardChg}\% \\
\bottomrule
\multicolumn{5}{@{}l}{$^{*}$ the flagged vLLM session (Section~\ref{sec:trust}).}
\end{tabular}
\end{table}

\begin{table*}[t]
\centering
\caption{GB10Bench on \val{nCommonTasks} shared tasks.
Each cell gives single call / agent.
Counts include repeated submissions.
Scores weight tasks equally, and EpSG uses the \val{bxJudged} judged tasks.
Rows are ordered by single-call chip EpSG.}
\label{tab:leader}
\footnotesize
\setlength{\tabcolsep}{3pt}
\definecolor{lbNavy}{HTML}{142F43}\definecolor{lbBlue}{HTML}{006DA5}\definecolor{lbOrange}{HTML}{BA4600}
\rowcolors{3}{white}{blue!6}
\begin{tabular}{@{}l*{8}{c}@{}}
\rowcolor{lbNavy}\color{white}\bfseries Model and precision & \multicolumn{4}{c}{\color{white}\bfseries Goals} & \multicolumn{3}{c}{\color{white}\bfseries Chip energy (J)} & \color{white}\bfseries Board (J) \\
\rowcolor{blue!12}\textcolor{lbBlue}{\textbf{Single call}} / \textcolor{lbOrange}{\textbf{Agent}} & Submitted & Completed & Judged & Correct & EpG & EpCG & \textbf{EpSG} & \textbf{EpSG} \\
Qwen3 30B A3B 2507 FP8 & \textcolor{lbBlue}{46}\,/\,\textcolor{lbOrange}{46} & \textcolor{lbBlue}{46}\,/\,\textcolor{lbOrange}{42} & \textcolor{lbBlue}{28}\,/\,\textcolor{lbOrange}{28} & \textcolor{lbBlue}{18}\,/\,\textcolor{lbOrange}{20} & \textcolor{lbBlue}{654}\,/\,\textcolor{lbOrange}{4,114} & \textcolor{lbBlue}{654}\,/\,\textcolor{lbOrange}{4,506} & \textcolor{lbBlue}{\textbf{760}}\,/\,\textcolor{lbOrange}{3,523} & \textcolor{lbBlue}{\textbf{1,100}}\,/\,\textcolor{lbOrange}{5,100} \\
Qwen3 4B 2507 FP8 & \textcolor{lbBlue}{46}\,/\,\textcolor{lbOrange}{46} & \textcolor{lbBlue}{46}\,/\,\textcolor{lbOrange}{43} & \textcolor{lbBlue}{28}\,/\,\textcolor{lbOrange}{28} & \textcolor{lbBlue}{20}\,/\,\textcolor{lbOrange}{24} & \textcolor{lbBlue}{866}\,/\,\textcolor{lbOrange}{4,968} & \textcolor{lbBlue}{866}\,/\,\textcolor{lbOrange}{5,315} & \textcolor{lbBlue}{934}\,/\,\textcolor{lbOrange}{\textbf{3,381}} & \textcolor{lbBlue}{1,331}\,/\,\textcolor{lbOrange}{\textbf{4,830}} \\
gpt-oss 20B MXFP4 & \textcolor{lbBlue}{46}\,/\,\textcolor{lbOrange}{46} & \textcolor{lbBlue}{46}\,/\,\textcolor{lbOrange}{43} & \textcolor{lbBlue}{28}\,/\,\textcolor{lbOrange}{28} & \textcolor{lbBlue}{19}\,/\,\textcolor{lbOrange}{21} & \textcolor{lbBlue}{1,067}\,/\,\textcolor{lbOrange}{5,690} & \textcolor{lbBlue}{1,067}\,/\,\textcolor{lbOrange}{6,087} & \textcolor{lbBlue}{1,352}\,/\,\textcolor{lbOrange}{6,829} & \textcolor{lbBlue}{1,962}\,/\,\textcolor{lbOrange}{9,762} \\
Qwen3 4B 2507 bf16 & \textcolor{lbBlue}{46}\,/\,\textcolor{lbOrange}{46} & \textcolor{lbBlue}{46}\,/\,\textcolor{lbOrange}{43} & \textcolor{lbBlue}{28}\,/\,\textcolor{lbOrange}{28} & \textcolor{lbBlue}{20}\,/\,\textcolor{lbOrange}{23} & \textcolor{lbBlue}{1,523}\,/\,\textcolor{lbOrange}{8,498} & \textcolor{lbBlue}{1,523}\,/\,\textcolor{lbOrange}{9,091} & \textcolor{lbBlue}{1,400}\,/\,\textcolor{lbOrange}{6,264} & \textcolor{lbBlue}{2,028}\,/\,\textcolor{lbOrange}{9,042} \\
Mistral 7B bf16 (vLLM)$^{*}$ & \textcolor{lbBlue}{136}\,/\,\textcolor{lbOrange}{132} & \textcolor{lbBlue}{136}\,/\,\textcolor{lbOrange}{120} & \textcolor{lbBlue}{82}\,/\,\textcolor{lbOrange}{82} & \textcolor{lbBlue}{48}\,/\,\textcolor{lbOrange}{53} & \textcolor{lbBlue}{1,921}\,/\,\textcolor{lbOrange}{12,726} & \textcolor{lbBlue}{1,921}\,/\,\textcolor{lbOrange}{13,937} & \textcolor{lbBlue}{2,509}\,/\,\textcolor{lbOrange}{11,283} & \textcolor{lbBlue}{3,519}\,/\,\textcolor{lbOrange}{15,787} \\
Mistral 7B bf16 (SGLang) & \textcolor{lbBlue}{139}\,/\,\textcolor{lbOrange}{139} & \textcolor{lbBlue}{139}\,/\,\textcolor{lbOrange}{130} & \textcolor{lbBlue}{85}\,/\,\textcolor{lbOrange}{85} & \textcolor{lbBlue}{49}\,/\,\textcolor{lbOrange}{55} & \textcolor{lbBlue}{1,892}\,/\,\textcolor{lbOrange}{11,233} & \textcolor{lbBlue}{1,892}\,/\,\textcolor{lbOrange}{12,016} & \textcolor{lbBlue}{2,510}\,/\,\textcolor{lbOrange}{9,780} & \textcolor{lbBlue}{3,586}\,/\,\textcolor{lbOrange}{13,902} \\
Granite 3.3 8B bf16 & \textcolor{lbBlue}{46}\,/\,\textcolor{lbOrange}{46} & \textcolor{lbBlue}{46}\,/\,\textcolor{lbOrange}{43} & \textcolor{lbBlue}{28}\,/\,\textcolor{lbOrange}{28} & \textcolor{lbBlue}{18}\,/\,\textcolor{lbOrange}{18} & \textcolor{lbBlue}{3,201}\,/\,\textcolor{lbOrange}{15,171} & \textcolor{lbBlue}{3,201}\,/\,\textcolor{lbOrange}{16,229} & \textcolor{lbBlue}{3,278}\,/\,\textcolor{lbOrange}{13,905} & \textcolor{lbBlue}{4,687}\,/\,\textcolor{lbOrange}{19,654} \\
Mistral Small 3.2 24B 2506 bf16 & \textcolor{lbBlue}{63}\,/\,\textcolor{lbOrange}{63} & \textcolor{lbBlue}{63}\,/\,\textcolor{lbOrange}{62} & \textcolor{lbBlue}{42}\,/\,\textcolor{lbOrange}{42} & \textcolor{lbBlue}{30}\,/\,\textcolor{lbOrange}{36} & \textcolor{lbBlue}{7,345}\,/\,\textcolor{lbOrange}{53,143} & \textcolor{lbBlue}{7,345}\,/\,\textcolor{lbOrange}{54,324} & \textcolor{lbBlue}{7,459}\,/\,\textcolor{lbOrange}{33,465} & \textcolor{lbBlue}{10,718}\,/\,\textcolor{lbOrange}{48,054} \\
\hiderowcolors
\multicolumn{9}{@{}l}{Bold marks the lowest EpSG for each workflow and boundary. All rows use vLLM unless marked SGLang. $^{*}$Flagged session (Section~\ref{sec:trust}).}
\end{tabular}

\end{table*}

\subsection{Where GPU and package estimates diverge}
Table~\ref{tab:readings} compares the two Mistral 7B serving engines.
For single calls, SGLang used \val{bxEngLinGpuJ}~J more GPU energy and \val{bxEngLinCpuJ}~J less CPU energy per success than the first vLLM session.
The rest of the chip rose by \val{bxEngLinRestJ}~J, leaving package EpSG within 0.1\%.
For agents, the GPU counter showed a \val{bxEngAgGpu}\% change and the package counter \val{bxEngAgChip}\%.
CPU power drift in the first vLLM session limits both comparisons.
Section~\ref{sec:trust} compares energy per completed goal across both sessions.

\begin{table}[t]
\centering
\caption{Mistral 7B EpSG change (\%) from the flagged vLLM session to SGLang; both ran judged tasks, whereas the later rerun did not, so Fig.~\ref{fig:trust}D uses EpCG. Negative values are savings. GPU denotes the firmware counter.}
\label{tab:readings}
\footnotesize
\setlength{\tabcolsep}{5pt}
\rowcolors{2}{white}{blue!6}
\begin{tabular}{@{}lrrrrr@{}}
\toprule
Workflow & GPU & DCGM & CPU & Chip & Board \\
\midrule
Single call & \val{bxEngLinGpu} & \val{bxEngLinDcgm} & \val{bxEngLinCpu} & \val{bxEngLinChip} & \val{bxEngLinBoard} \\
Agent & \val{bxEngAgGpu} & \val{bxEngAgDcgm} & \val{bxEngAgCpu} & \val{bxEngAgChip} & \val{bxEngAgBoard} \\
\bottomrule
\end{tabular}
\end{table}

In a separate analysis of the main campaign, we compared vLLM options within task categories, excluding the flagged session.
We used the first retained submission per task, model configuration and workflow.
We held the workflow fixed for model comparisons and the model fixed for workflow comparisons.
We retained options with at least 50\% success on judged goals and compared groups with at least two such options.
In \val{decClear} of \val{decTotal} eligible comparisons, the second-lowest package EpSG exceeded the lowest by more than 5\%.
The GPU counter identified the same lowest-energy option in all \val{decClear} cases.

\subsection{Incorrect answers}

Among judged single calls, wrong answers used \val{wrongLinX} times as much chip energy and generated \val{wrongTokX} times as many output tokens on average as correct answers.
The median wrong answer used more energy than the median correct one in \val{wrongLinAll} single-call configurations, by \val{wrongMedLo} to \val{wrongMedHi} times, and in \val{wrongAgN} of \val{wrongAgTot} agent configurations.
Task difficulty may affect both answer length and correctness.
EpSG includes the energy of these errors without counting them as successes.

\subsection{The leaderboard and dataset}
The leaderboard~\cite{gb10benchsite} shows Table~\ref{tab:leader} at each of the five readings, with the rank of every configuration.
Its goal energy view reports the gross, dynamic and attributed energy of every task or task category as EpG, EpCG or EpSG.
Each row links to the goals behind it, and each goal to its \toolname{} report, which lists every attempt, model call, reading and check.
A reader can trace any published score to the attempt windows and readings that produced it, and recompute it in the browser with the released code and SQL queries.
The release includes task definitions, fixed checks, retry rules and serving settings.

Beyond this paper, each attempt is a labelled example with all fifteen readings as targets, for predicting the energy of a goal from the model, precision, engine, workflow, task category and token counts.
The raw rail, counter and DCGM samples allow new short window methods and mappings between readings, such as estimating board power from the chip counters, to be tested against the counters.
The agent phases, retries and failed attempts support studies of agent cost.

\section{Scope and Limitations}
\label{sec:limits}

We measured one Acer Veriton GN100, one of several desktop
systems built on the NVIDIA GB10; Other systems in this family exposing the same
measurement interfaces can be measured with
\toolname{} in the same way.
The coefficients in Eq.~\eqref{eq:board} were fitted to
measurements on this system and have yet to be evaluated
on other GB10 systems.
In the absence of a published circuit map, we established
the relationships among the readings empirically through
counter and rail comparisons (Section~\ref{sec:readings}).
Agreement between readings weakens on windows shorter than a second (Section~\ref{sec:trust}).
The 5\% threshold is descriptive, and small differences
require repeated measurements to establish their
reproducibility.
CPU power rose during the first vLLM session, and the
later rerun contained too few shared judged tasks to
establish a repeatable engine saving per successful goal.
\section{Conclusion}
\label{sec:conclusion}

The fifteen readings on the GB10 answer different questions about the same AI goal.
The energy of a successful goal depends on both the reading and the attempts counted, as the opening example showed.

Reading the meters together also showed when a result needed a closer look.
The median difference between the chip rail and the package counter fell from \val{trustLtHalf}\% on attempts shorter than half a second to \val{trustGeSixteen}\% on attempts of 16~s or more, and faulty rail records stood out even on long attempts.
In one serving session the CPU\_P rail showed rising CPU power that GPU readings alone would have missed.

GB10Bench showed that a reading can keep the ranking of deployment choices yet change the size of their differences.
The GPU counter, DCGM, the package counter and the board ranked all eight configurations in the same order in each workflow, but the lead of the best agent over the runner-up grew from \val{bxAgLeadGpu}\% on the GPU counter to \val{bxAgLeadBoard}\% at the board.
For Mistral 7B single calls, a rise in GPU energy and a fall in CPU energy left package energy per successful goal nearly unchanged.

A GB10 benchmark should therefore report the reading with each score, count every attempt, check scores against an overlapping reading, avoid conclusions from sub-second windows, and watch CPU power across a session before comparing engines.
We release \toolname{}, the measurements and the leaderboard so that another lab can trace a published score back to its attempts and repeat the comparison on its own GB10.

\section*{Acknowledgment}
Generative AI tools assisted with drafting and editing the text, preparing figures, and writing analysis code; the authors verified all content and take responsibility for it.

\bibliographystyle{IEEEtran}
\bibliography{refs}

\end{document}